\documentclass[a4paper,11pt]{article}
\usepackage{jinstpub} 
\usepackage{lineno}
\usepackage{siunitx}
\usepackage{xcolor}
\usepackage{subcaption}

\title{\boldmath The ATLAS High-Granularity Timing Detector for the HL-LHC: project status and results}

\author{Guilherme T. Saito, Marco A. L. Leite, on behalf of the ATLAS HGTD collaboration}
\affiliation{Universidade de São Paulo\\
São Paulo, Brazil}

\emailAdd{g.saito@cern.ch}

\abstract{The HGTD is a novel detector introduced by ATLAS to augment the new all-silicon Inner Tracker (ITk) in the pseudorapidity range from 2.4 to 4.0, adding the capability to measure charged-particle trajectories in time as well as in space. Two double-sided layers of silicon sensors will provide precision timing information for charged particles, with a resolution as good as 30 ps per track. This information will help assign each track to the correct vertex, recovering the ATLAS reconstruction performance at HL-LHC by enhancing the experiment's pile-up rejection and also providing bunch-by-bunch luminosity measurements. Readout cells have a size of 1.3mm x 1.3 mm, leading to a highly granular detector with 3.6 million channels. Low-Gain Avalanche Detectors (LGAD) technology has been chosen as it provides enough gain to reach the large signal over noise ratio needed while maintaining rapid signal rise time. The requirements and overall specifications of the HGTD will be presented as well as the technical design and the project status. The R\&D efforts on the detector components and construction, supported by laboratory and test beam results, will also be described.}


\begin{document}
\maketitle
\flushbottom


\let\thefootnote\relax\footnotetext{Copyright 2026 CERN for the benefit of the ATLAS Collaboration. CC-BY-4.0 license.}

\section{Introduction}
By 2030, the High Luminosity-LHC (HL-LHC) will enable much more precise measurements of the Standard Model and searches for phenomena beyond it. The HL-LHC should deliver to the ATLAS experiment at least \SI{3000}{\per\femto\barn} of proton proton collision data until 2040, about six times all the data accumulated since the start of LHC operations in 2010.

\begin{figure}[ht!]
    \centering
    \begin{subfigure}{0.37\textwidth}
        \includegraphics[width=\columnwidth]{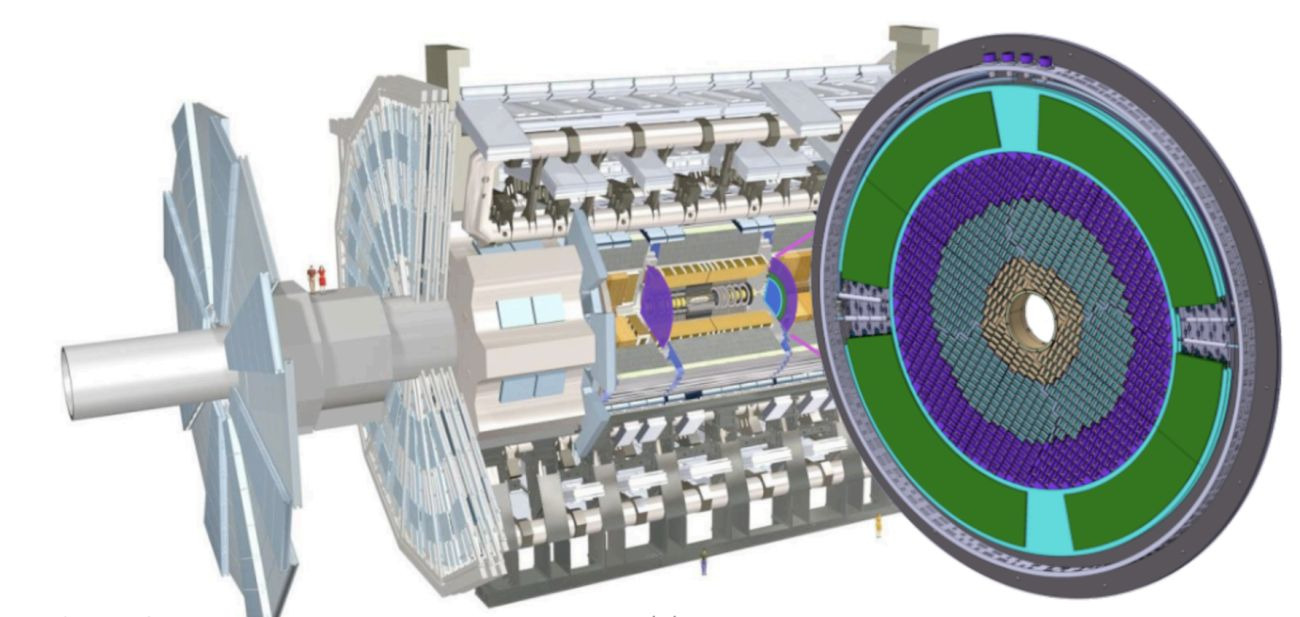}
    \end{subfigure}
    \begin{subfigure}{0.28\textwidth}
        \includegraphics[width=\columnwidth]{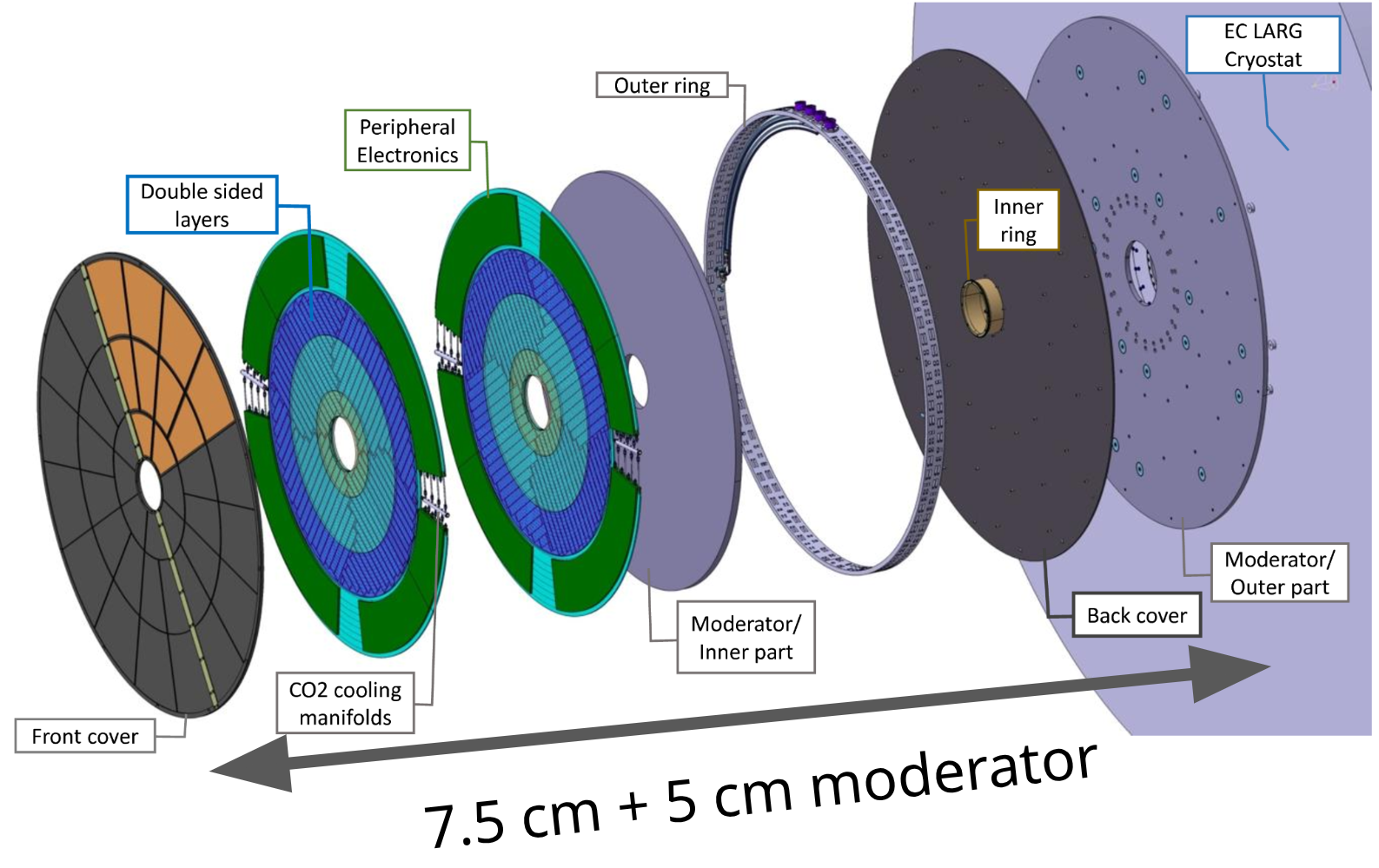}
    \end{subfigure}
    
    \caption{Layout of the HGTD within the forward region of the ATLAS detector. Two instrumented
disks with sensors in blue on each side of the experiment are shown in an exploded view with the
peripheral electronics in green. Adapted from \cite{ATLASCollaboration2020TechnicalUpgrade}}
    \label{hgtd}
\end{figure}

\begin{figure}[ht!]
    \centering
    \begin{subfigure}{0.35\textwidth}
        \includegraphics[width=\columnwidth]{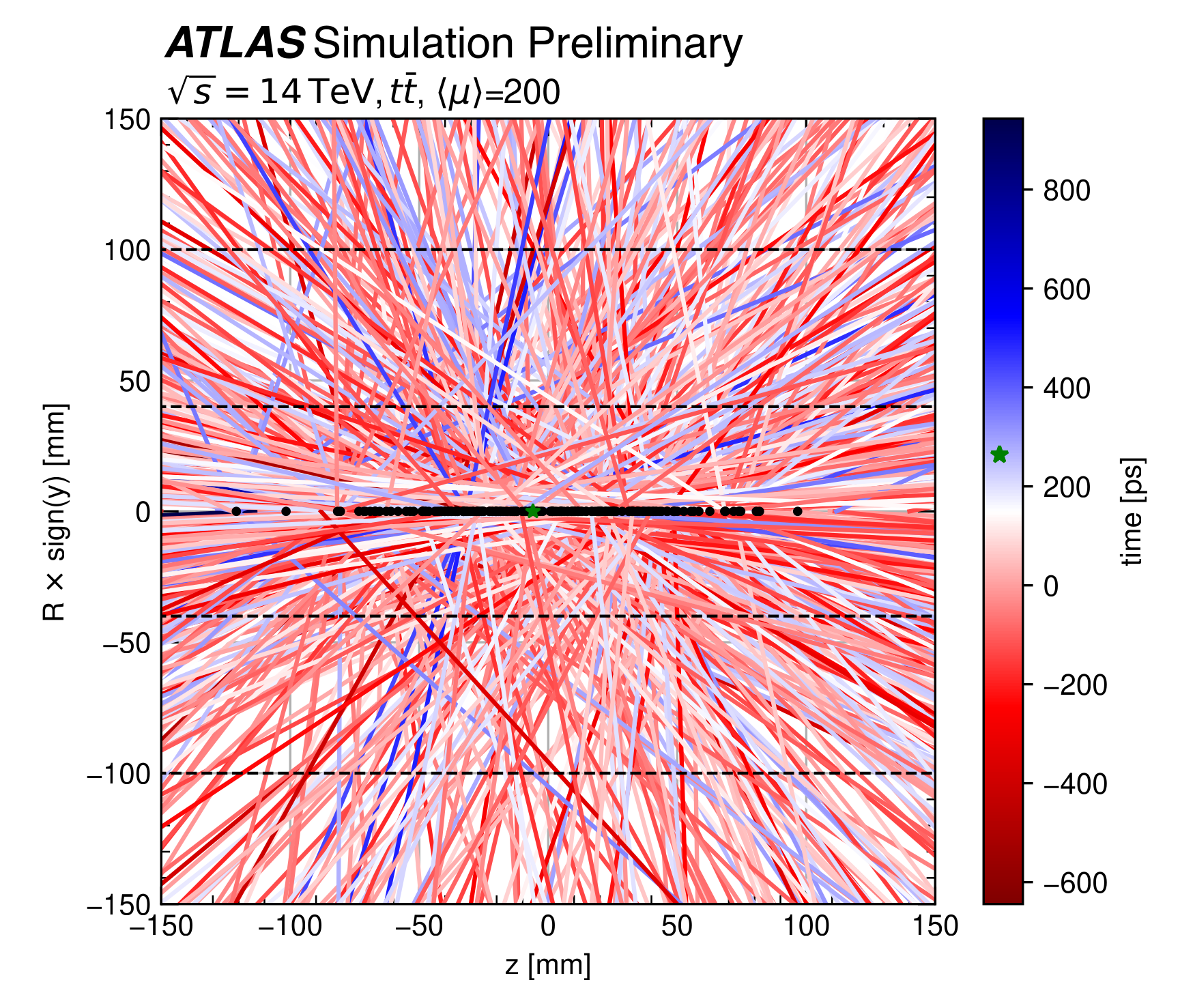}
    \end{subfigure}
    \begin{subfigure}{0.35\textwidth}
        \includegraphics[width=\columnwidth]{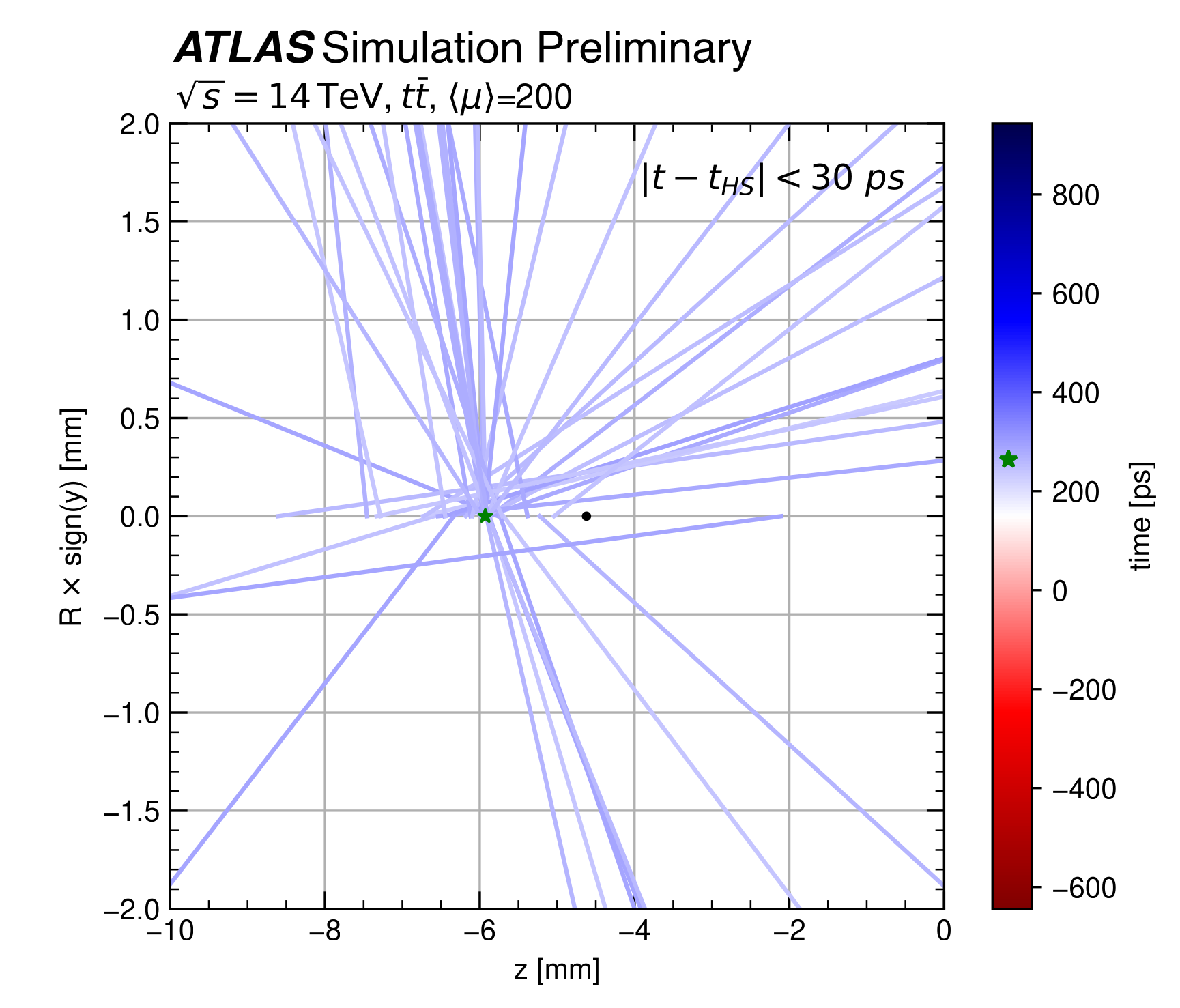}
    \end{subfigure}

    \caption{\textbf{Left:} Simulation of the particle tracks reconstructed inside ATLAS for a single bunch crossing after the HL-LHC upgrade. 
    \textbf{Right:} The paths of particles within a 30ps window, showcasing the impact of HGTD. Adapted from \cite{ATL-PHYS-PUB-2023-023}}
    \label{4d idea}

\end{figure}

To deliver this amount of data, the HL-LHC is designed to achieve an instantaneous luminosity of \SI{7.5e34}{\per\centi\meter\squared\per\second} creating a challenging scenario for track-vertex reconstruction, with a maximum of 200 simultaneous proton-proton collisions (pile-up) occurring at every bunch crossing.
To cope with the increased pile-up, the ATLAS experiment is undergoing a series of upgrades. In the forward region, ATLAS will be instrumented by an all new High-Granularity Timing Detector, illustrated on Figure \ref{hgtd}, able to separate in time tracks with a resolution of tens of picoseconds. As the collisions are spread in time, with an RMS of about 175 ps within a bunch crossing, measuring the arrival time of each track with a resolution of tens of picoseconds, will enable ATLAS to associate tracks to vertices even if the spatial resolution is not sufficient, as it is illustrated in Figure \ref{4d idea}.

HGTD will cover the region of  $2.4 < |\eta| < 4.0$ on both sides of the collision point in the ATLAS detector. 
Each side is composed of two double-sided layer disks with a diameter of about \SI{2}{\meter}, installed in the region between the barrel and the endcap calorimeters in a volume 12 cm thick.
The detector is instrumented with \SI{6}{\meter\squared} of semiconductor sensors segmented into about 3.6 million pixels of $\SI{1.3}{\milli\meter} \times \SI{1.3}{\milli\meter}$, a compromise between occupancy and active area.
The target is a timing resolution of 30 ps per track at the beginning of operation, remaining below 50 ps at the end of the detector lifetime as the performance of the sensors are degraded as radiation dose accumulates. In addition to its role in pile-up suppression, the HGTD will also provide bunch-by-bunch luminosity measurements for ATLAS.

\begin{figure}[ht!]
    \centering
    \begin{subfigure}{0.6\textwidth}
        \includegraphics[width=\columnwidth]{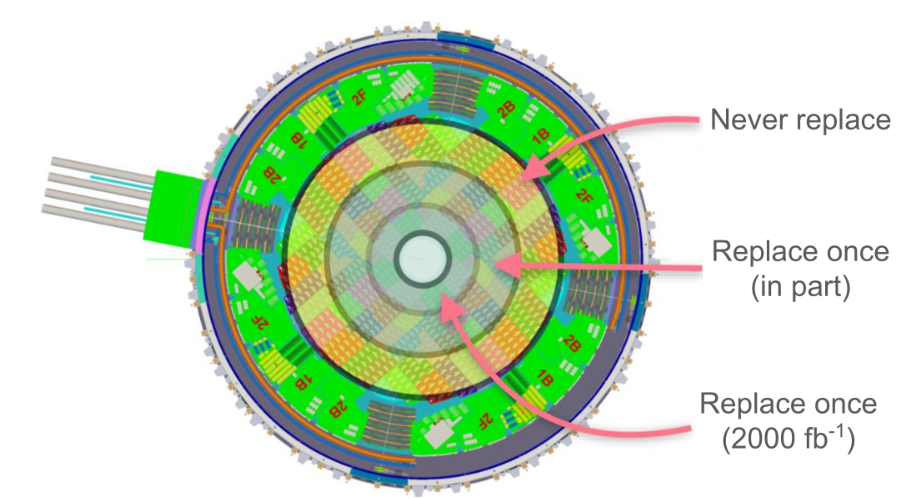}
    \end{subfigure}
    \begin{subfigure}{0.35\textwidth}
        \includegraphics[width=\columnwidth]{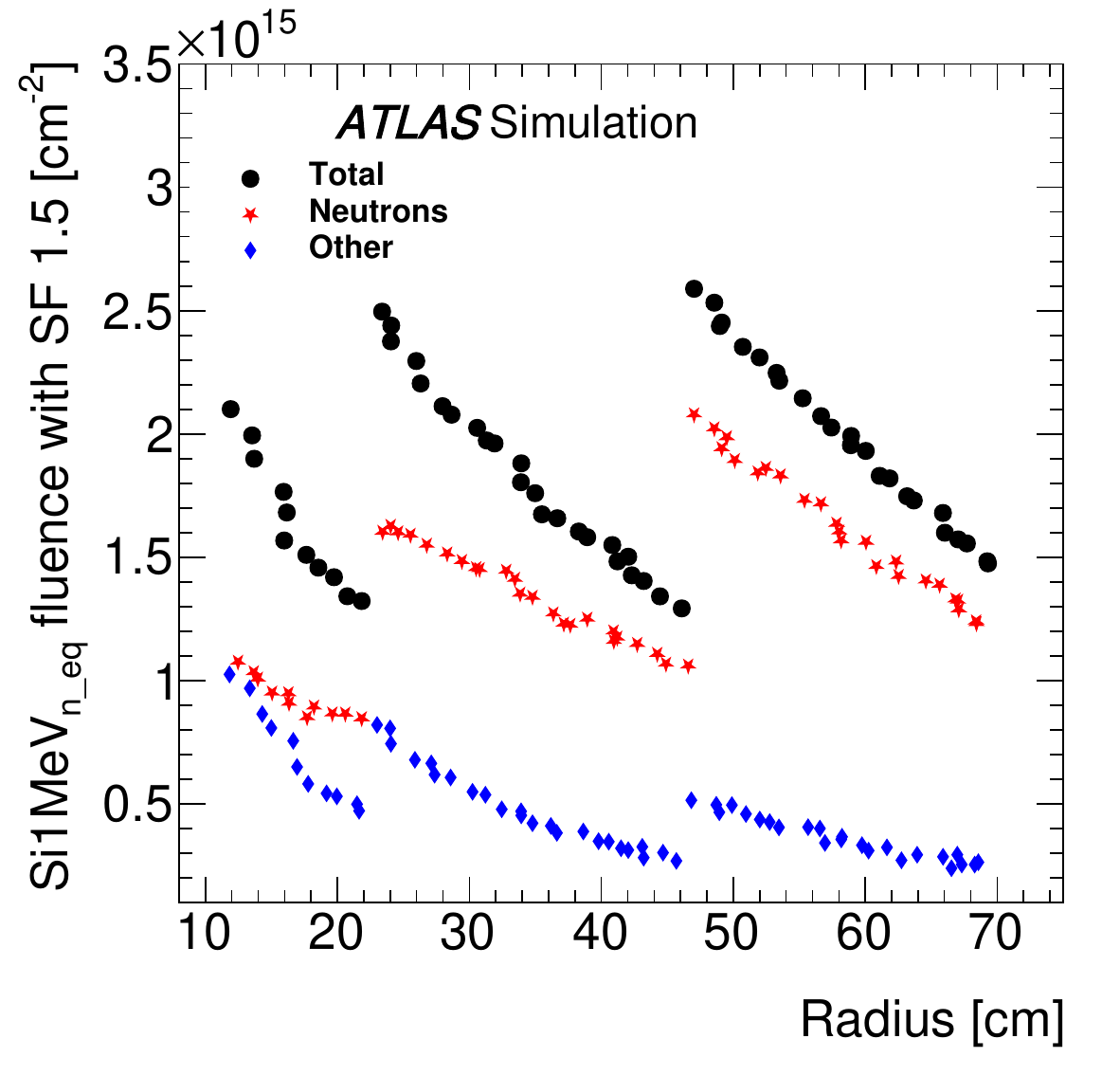}
    \end{subfigure}
    
    \caption{\textbf{Left:} A drawing of one HGTD disk illustrating the replacement plan for the sensors.
    \textbf{Right:} A simulation, including safety factors, of the maximum expected fluence with the planned replacements \cite{SHI2020164382}.
    }
    \label{plan}
\end{figure}

The radiation environment is a major constraint for the HGTD electronics design, with the innermost region reaching a fluence of \SI{2.5e15}{n_{eq}\per\centi\meter\squared} and a total ionizing dose of \SI{2}{\mega\gray} (Si) over the lifetime of the experiment.
As the radiation damage is function of the radius, the HGTD sensor modules are installed in three regions, with the outermost ring never replaced, part of the middle one is replaced once (after \SI{2000}{\per\femto\barn}) and the innermost replaced fully every \SI{2000}{\per\femto\barn} in case the operation goes beyond \SI{3000}{\per\femto\barn}.
With this plan, the hit resolution remains close to 35 ps in the beginning and degrades only moderately in the replaced regions, as shown in Figure \ref{plan}. 

In the next sections, the sensors, the readout ASIC, the modules that combines them, the peripheral electronics and the construction of HGTD are presented together with their present production status.

\section{Modules}
The basic assembly unit of HGTD is the module, which is made of a pair of Low-Gain Avalanche Diode (LGAD) sensor bump-bonded to a readout ASIC. The modules are mounted on the disks in groups that can be swapped during the shutdown periods of LHC.
\subsection{Sensors}
LGADs are silicon sensors based on a n-on-p structure to which a highly doped p-type gain layer is added close to the semiconductor junction. When the electrons produced by a charged particle drift into this layer, the high local electric field starts an avalanche that multiplies the signal charge by a factor of 10 to 50. This internal charge multiplication increases the signal to noise ratio and the thin active layer (\SI{50}{\micro\meter}) provide a steeper signal rise time and a small Landau fluctuation, which  results in tens of picosecond timing resolution.
For HGTD sensors, carbon is implanted in the gain layer to improve the radiation hardness, mitigating the removal of acceptors in the gain layer of the device. 

The HGTD sensors were designed by IHEP and USTC and fabricated at IME (China).
Before irradiation the sensors operate at a bias of about 160 V with a gain of about 20 and provide a minimum collected charge of 10 fC. After the full irradiation dose (\SI{2.5e15}{n_{eq}\per\centi\meter\squared} and 2 MGy (Si) of total ionizing dose) the bias voltage must be raised to about 500 V to sustain a gain of about 8. Moreover, the minimum charge that the frontend electronics expects falls to 4 fC, with a worsening of the timing resolution to 50 ps. 

\subsection{ASIC}
The ASIC readout chip, called ALTIROC, is produced in the TSMC 130 nm technology and has 15 × 15 channels, matching the sensor array. Each channel includes an analog front-end, which amplifies and discriminates the LGAD signal, and two time-to-digital converter (TDC) that digitizes the time of arrival of the hit and the time-over-threshold, which is used to correct for the time walk. Hit counting circuits provide the data used for the luminosity measurement, and serialization logic sends the data out of the chip.
All the wafers are now fabricated and currently undergoing qualification tests. The first stage is wafer-level testing, performed on 12” wafers with 130 ASICs each, in which the logic functionality, the analog calibration and the pixel readout are verified. A second test of single ASICs is performed after hybridization.

\begin{figure}[h!]
    \centering
    \begin{subfigure}{0.20\textwidth}
        \includegraphics[width=\columnwidth]{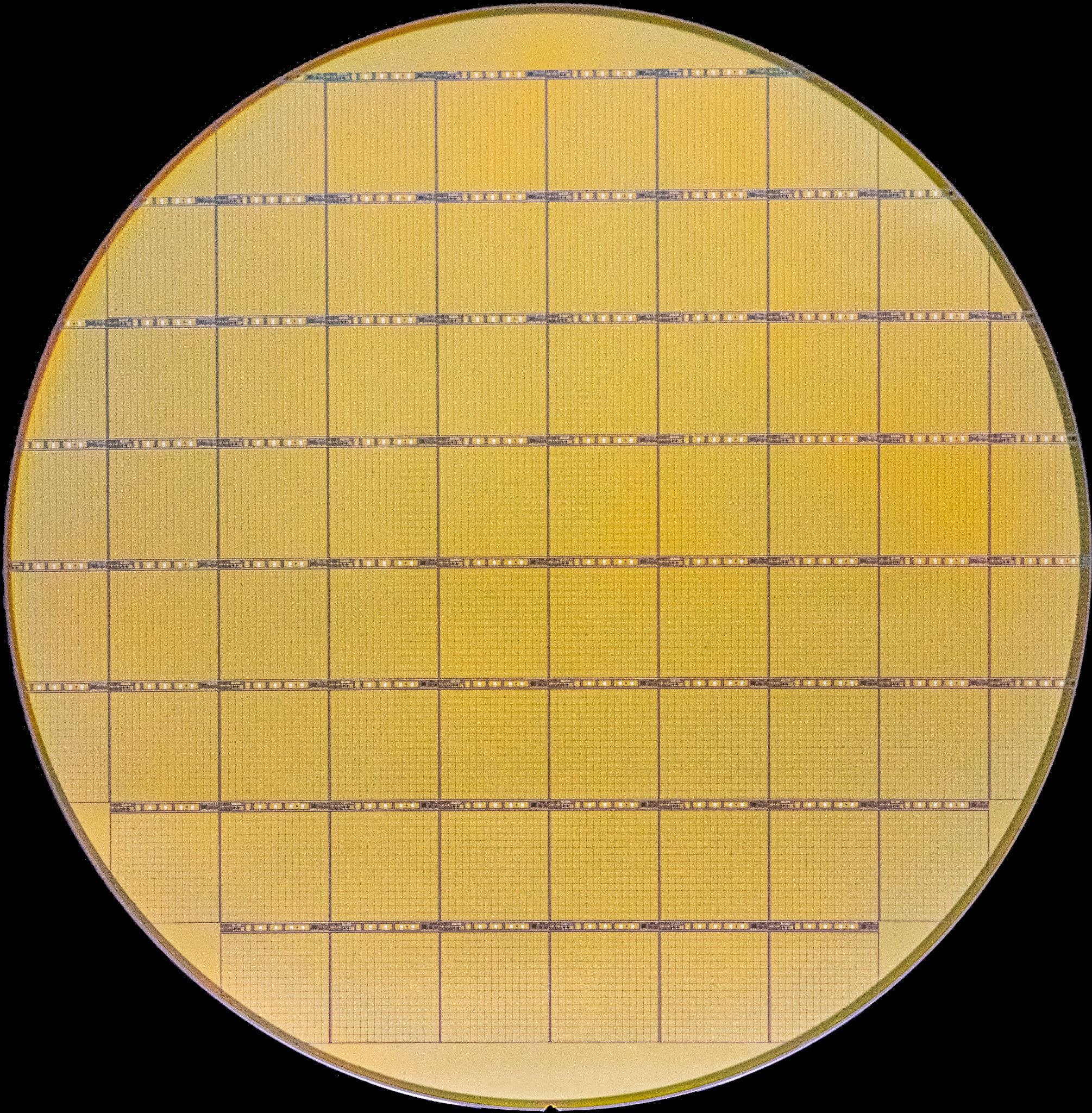}
    \end{subfigure}
    \begin{subfigure}{0.32\textwidth}
        \includegraphics[width=\columnwidth]{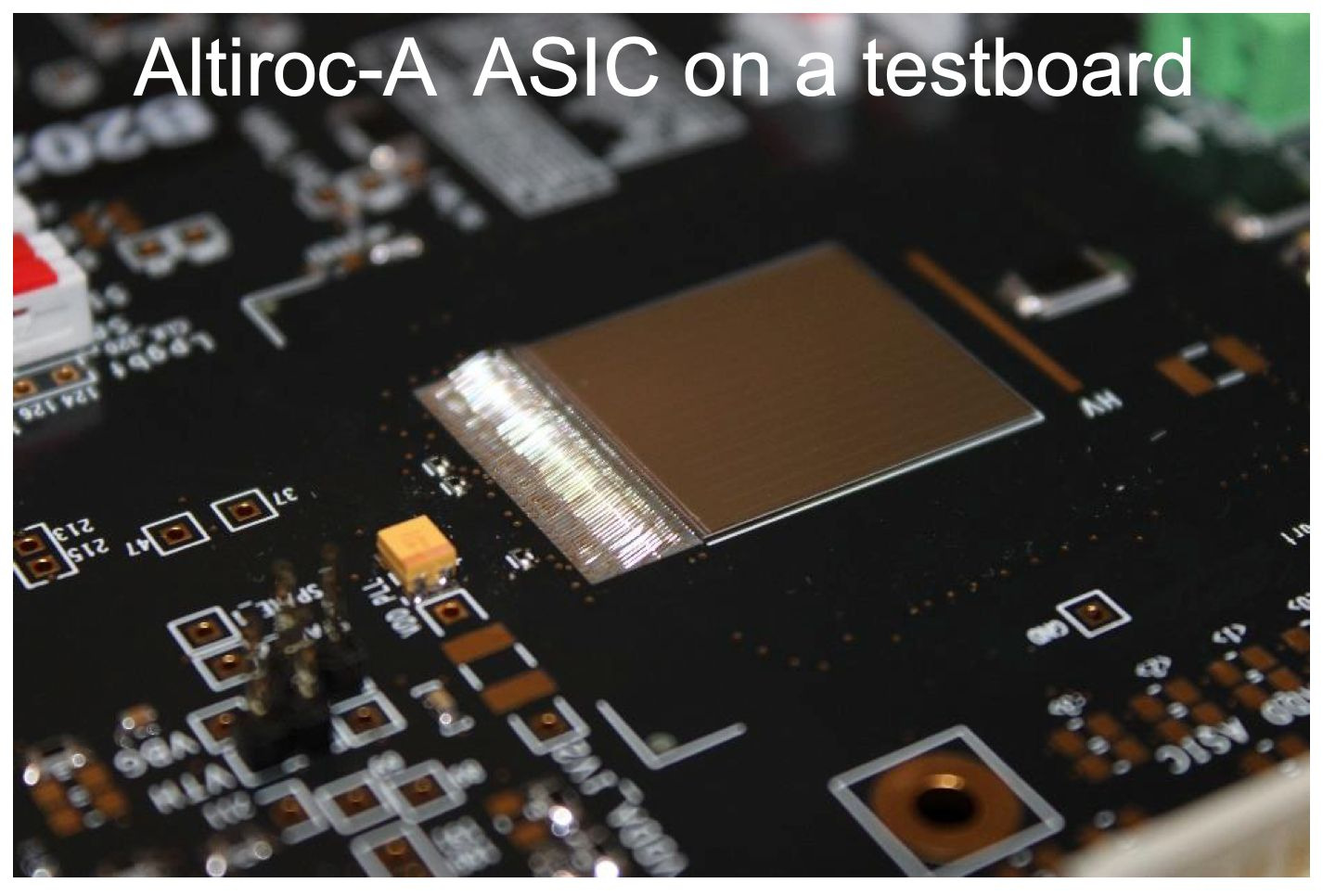}
    \end{subfigure}
    \caption{\textbf{Left:} A photograph of a LGAD wafer produced for HGTD.
    \textbf{Right:} An ALTIROC ASIC wirebonded to a readout board for tests with a production module.}
\end{figure}

\subsection{Results}

Several beam testing campaigns were conducted to characterize the sensors at the CERN SPS (pions) and at DESY (electron) beam lines. The sensors are mounted in a telescope of Mimosa sensors, which records the particle hit position and is used to extract the efficiency \cite{Aboulhorma_2026}. A fast (< 10 ps) and low-jitter timing reference based on a micro-channel plate (MCP) is used to extract the timing resolution of the LGAD sensors. The sensors are cooled to  \SI{-30}{\celsius} and the devices are tested before and after irradiation with neutrons at several fluences: 0.8, 1.5 and \SI{2.5e15}{n_{eq}\per\centi\meter\squared}.

\begin{figure}[h!]
    \centering
    \begin{subfigure}{0.43\textwidth}
        \includegraphics[width=\columnwidth]{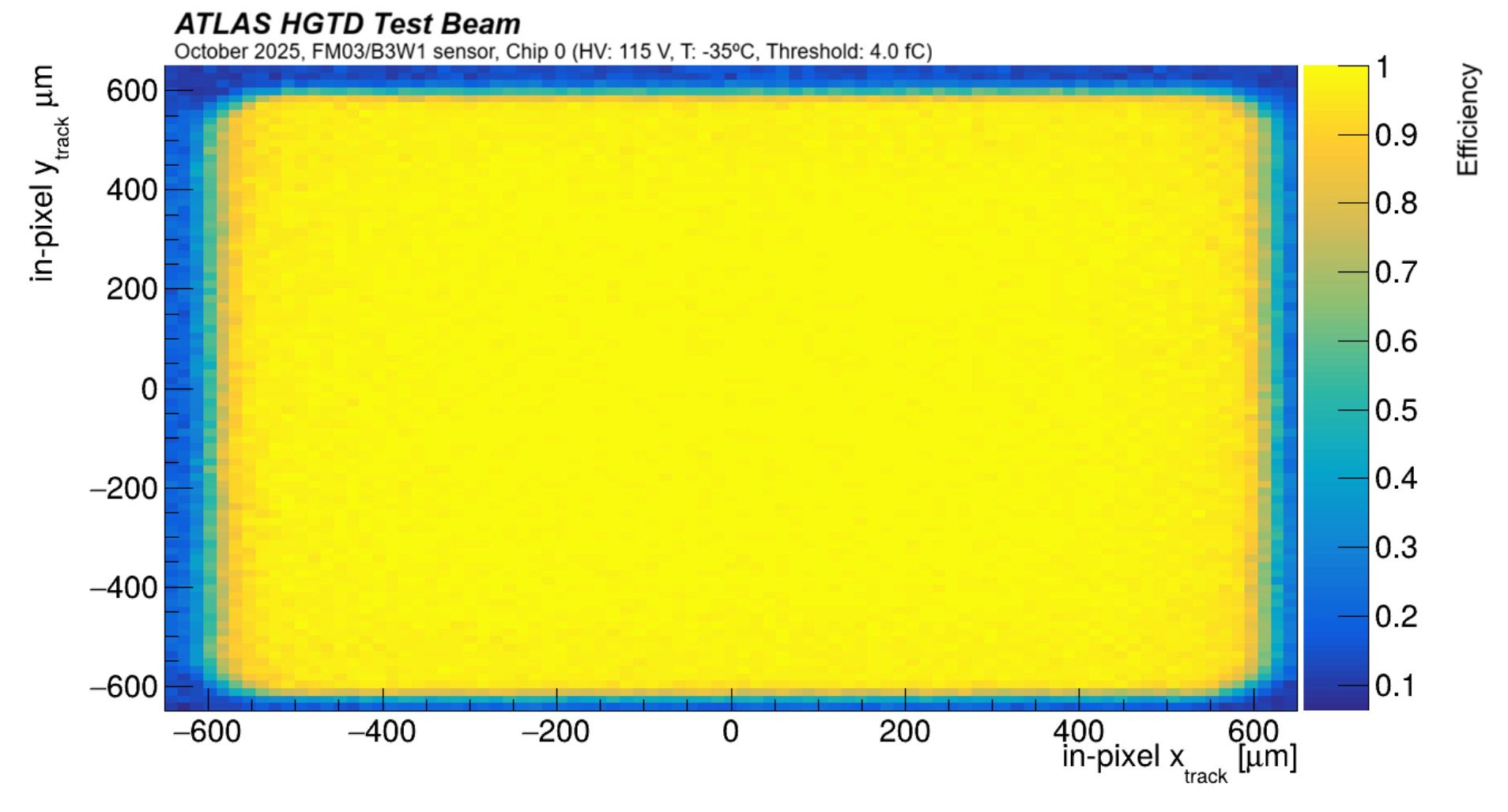}
    \end{subfigure}
    \begin{subfigure}{0.43\textwidth}
        \includegraphics[width=\columnwidth]{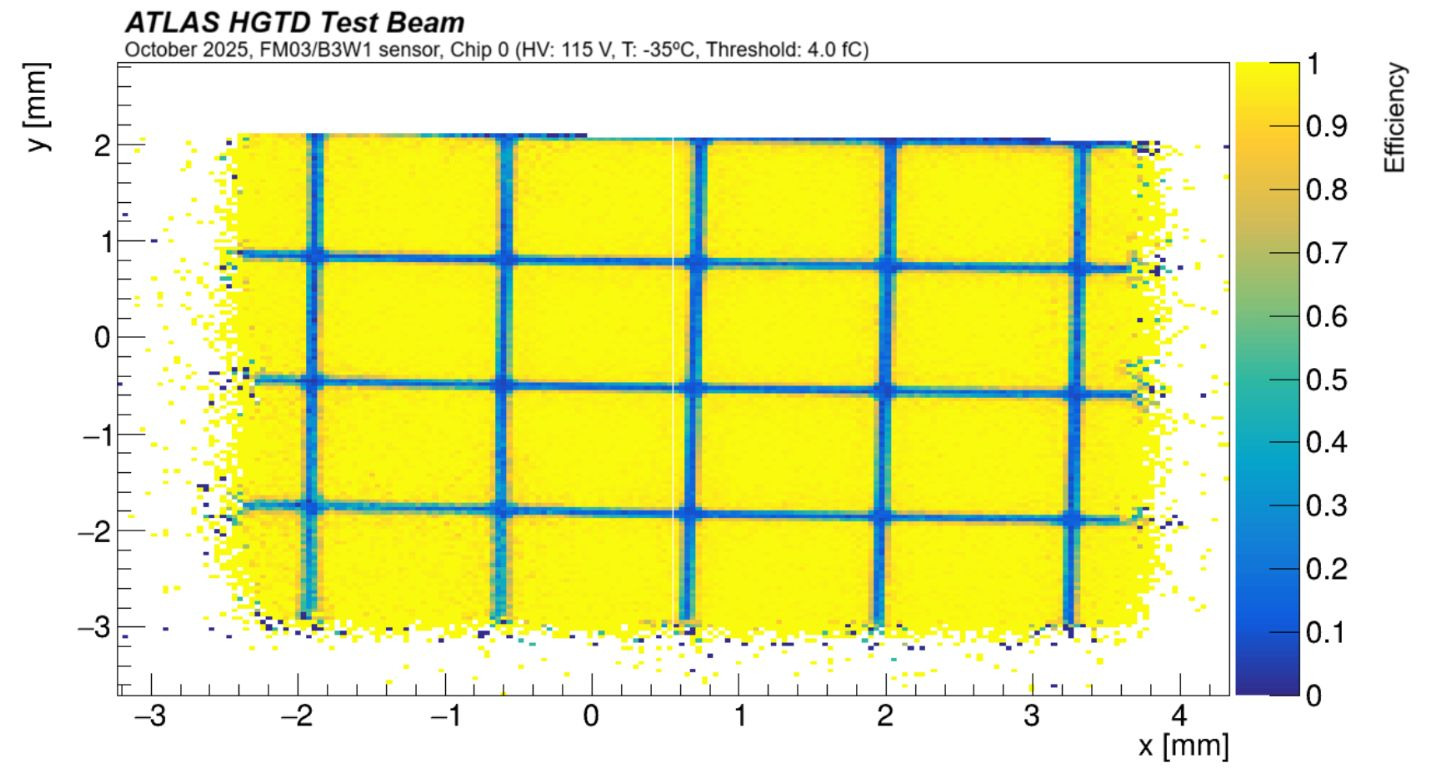}
    \end{subfigure}
    
    \caption{Hitmap of a single pad (\textbf{Left}) and for a region with many pads (\textbf{Right}) on a hybrid in the telescope acceptance region showing the efficiency in the active part (excluding the inter-pad region) is better than 98\%. Adapted from \cite{Fusté_2026}.
    }
    \label{results}
  
\end{figure}

With the sensor setup alone, only the efficiency of a few pixels can be assessed due to readout limitations. With the sensor + ASIC hybrids it is possible to read all 225 (15 × 15) pixels. The tests used the same beam line setup as already mentioned, but with a different data acquisition system (DAQ) for the ASIC readout, based on the same FPGA readout board used for the HGTD electronics development phase. Figure \ref{results} shows the hit map of a region of the hybrid obtained showing a high efficiency (> 98\%) over the pixels in the telescope acceptance area.

\section{Readout and Data Acquisition}

The readout and DAQ of HGTD are based on the Peripheral Electronic Boards (PEB), located at the rim of the HGTD, outside the active area, where the radiation is lower. The PEBs power the modules, provide the high voltage bias to the sensors, and handle the control and monitoring of the front-end modules. They also transfer the data from the modules to the DAQ system, using CERN designed transceivers conceived to handle the HL-LHC environment.
Six different board layouts are being designed to cover the geometry of the detector. Each PEB is a 22-layer PCB using a high density design, and the data is sent out through radiation-resistant optical links. The boards also bring the reference timing signal to the modules with controlled signal jitter and skew, so that the timing measurement is not degraded by the distribution of the clock.

\section{Construction and Outlook}

\begin{figure}[h!]
    \centering
    \begin{subfigure}{0.48\textwidth}
        \includegraphics[width=\columnwidth]{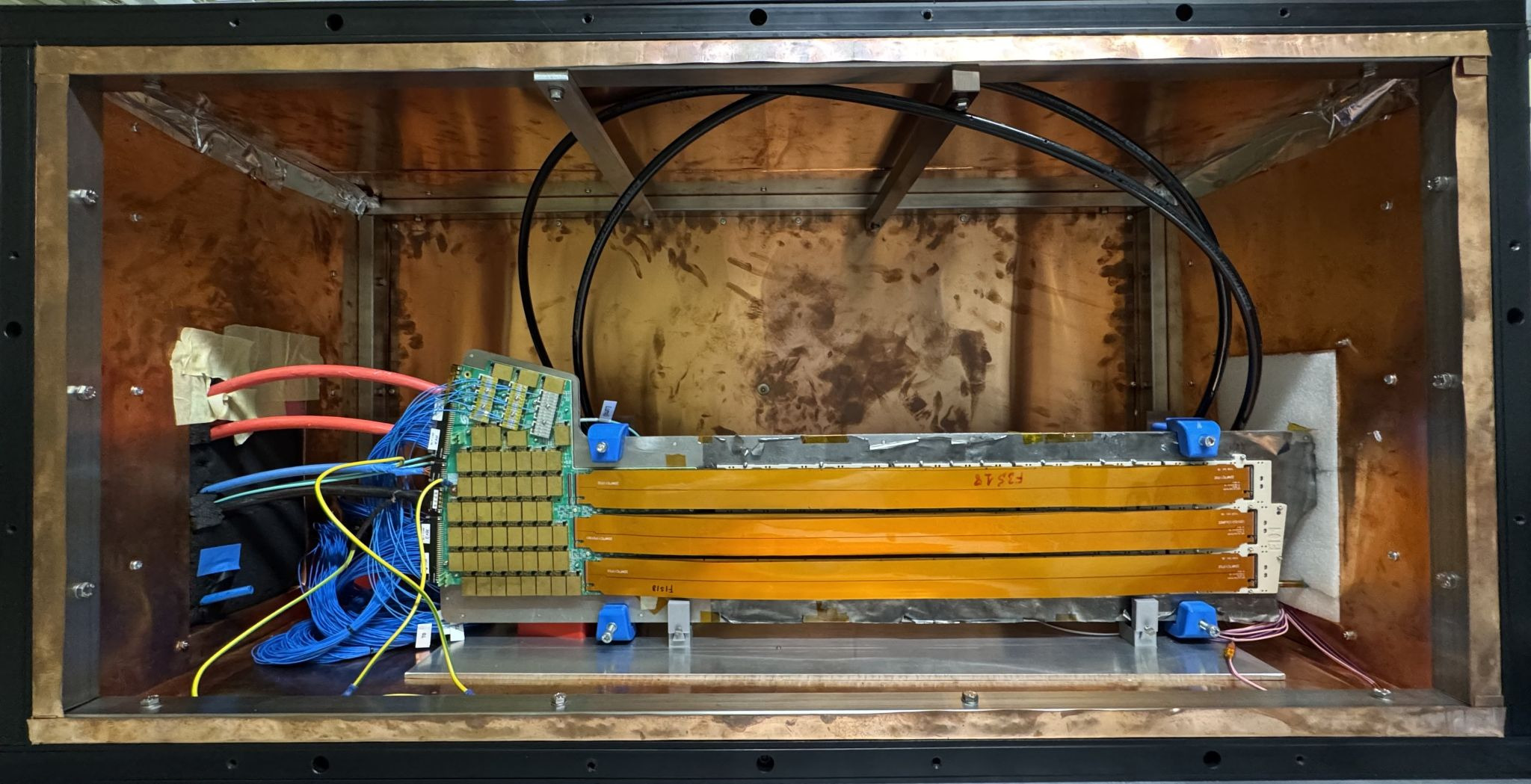}
    \end{subfigure}
    \begin{subfigure}{0.32\textwidth}
        \includegraphics[width=\columnwidth]{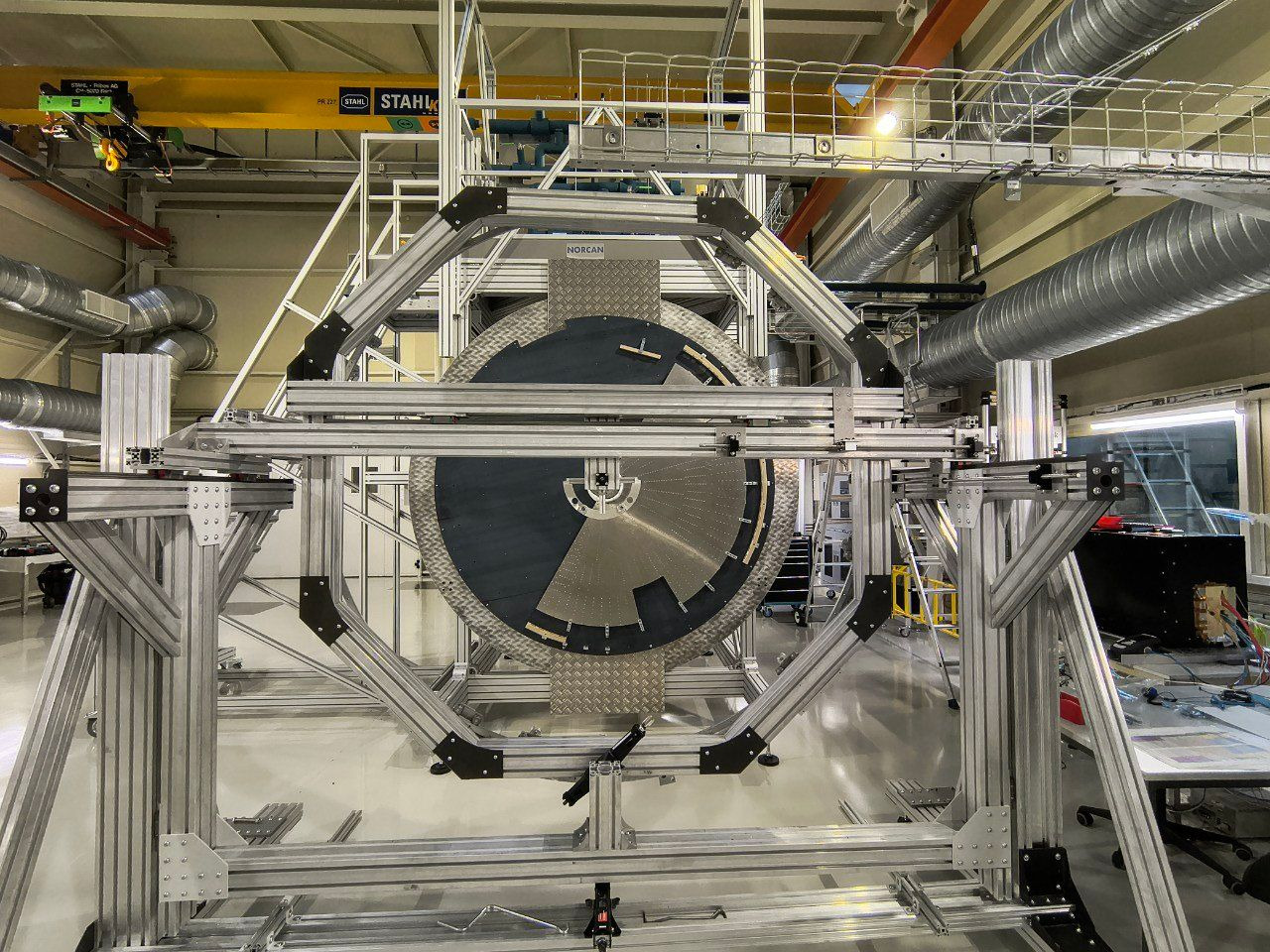}
    \end{subfigure}
    
    \caption{\textbf{Left:} The HGTD demonstrator in its first phase, with the first assembled PEB and 48 modules behind the  flex-PCB cables (horizontal on the image)
    }
    \label{demonstrator}
  
\end{figure}

A demonstrator, a full sector of the HGTD, was assembled at CERN, as seen on Figure \ref{demonstrator}. It is crucial for the development of the DAQ and the Detector Control System (DCS) software, as well as to validate the system integration. 
The demonstrator is also used to study the powering, the cooling, the control system, the electromagnetic interference (EMI) shielding and the grounding, as well as the assembly procedure. 

Exploring the full potential of the HL-LHC luminosity requires new technologies and ideas: 4D tracking reconstruction, which combines time and space; ultra-fast timing detectors with a resolution of tens of picoseconds; very high radiation tolerance and high-density electronics. The HGTD project is the convergence of solutions for these challenges. After years of extensive R\&D, the detector parts are now in production and the detector assembly starting at CERN. Moreover, the experience gained during the construction and operation of HGTD will provide important insights for the future timing detectors in experiments beyond HL-LHC.




\bibliographystyle{JHEP}
\bibliography{refs.bib}

@techreport{ATLASCollaboration2020TechnicalUpgrade,
    title = {{Technical Design Report: A High-Granularity Timing Detector for the ATLAS Phase-II Upgrade}},
    year = {2020},
    author = {{ATLAS Collaboration}},
    month = {6},
    url = {https://cds.cern.ch/record/2719855},
    institution = {CERN},
    address = {Geneva}
}

@techreport{ATL-PHYS-PUB-2023-023,
      collaboration = "ATLAS",
      title         = "{Investigating the impact of 4D Tracking in ATLAS Beyond
                       Run 4}",
      institution   = "CERN",
      reportNumber  = "ATL-PHYS-PUB-2023-023",
      address       = "Geneva",
      year          = "2023",
      url           = "https://cds.cern.ch/record/2870326",
      note          = "All figures including auxiliary figures are available at
                       https://atlas.web.cern.ch/Atlas/GROUPS/PHYSICS/PUBNOTES/ATL-PHYS-PUB-2023-023",
}

@article{SHI2020164382,
title = {Radiation campaign of HPK prototype LGAD sensors for the High-Granularity Timing Detector (HGTD)},
journal = {Nuclear Instruments and Methods in Physics Research Section A: Accelerators, Spectrometers, Detectors and Associated Equipment},
volume = {979},
pages = {164382},
year = {2020},
issn = {0168-9002},
doi = {https://doi.org/10.1016/j.nima.2020.164382},
url = {https://www.sciencedirect.com/science/article/pii/S0168900220307798},
author = {X. Shi and M.K. Ayoub and J. Barreiro Guimarães {da Costa} and H. Cui and R. Kiuchi and Y. Fan and S. Han and Y. Huang and M. Jing and Z. Liang and B. Liu and J. Liu and F. Lyu and B. Qi and K. Ran and L. Shan and L. Shi and Y. Tan and K. Wu and S. Xiao and T. Yang and Y. Yang and C. Yu and M. Zhao and X. Zhuang and L. Castillo García and E.L. Gkougkousis and C. Grieco and S. Grinstein and M. Leite and G.T. Saito and A. Howard and V. Cindro and G. Kramberger and I. Mandić and M. Mikuž and G. d’Amen and G. Giacomini and E. Rossi and A. Tricoli and H. Chen and J. Ge and C. Li and H. Liang and X. Yang and L. Zhao and Z. Zhao and X. Zheng and N. Atanov and Y. Davydov and J. Grosse-Knetter and J. Lange and A. Quadt and M. Schwickardi and S. Alderweireldt and A.S.C. Ferreira and S. Guindon and E. Kuwertz and C. Rizzi and S. Christie and Z. Galloway and C. Gee and Y. Jin and C. Labitan and M. Lockerby and S.M. Mazza and F. Martinez-Mckinney and R. Padilla and H. Ren and H.F.-W. Sadrozinski and B. Schumm and A. Seiden and M. Wilder and W. Wyatt and Y. Zhao and D. Han and X. Zhang}
}

@article{Aboulhorma_2026,
doi = {10.1088/1748-0221/21/03/P03021},
url = {https://doi.org/10.1088/1748-0221/21/03/P03021},
year = {2026},
month = {mar},
publisher = {IOP Publishing},
volume = {21},
number = {03},
pages = {P03021},
author = {Aboulhorma, A. and Ait Tamlihat, M. and Alfanda, H.M. and Atanova, O. and Atanov, N. and Azzouzi, I. and Barreiro Guimarães da Costa, J. and Beau, T. and Benchekroun, D. and Bendebba, F. and Bergamin, G. and Bimgdi, Y. and Blot, A. and Boikov, A. and Bonis, J. and Boumediene, D. and Brito, C. and Brogna, A.S. and Burger, A.M. and Cadamuro, L. and Cai, Y. and Cartalade, N. and Casanova Mohr, R. and Cherkaoui El Moursli, R. and Che, Y. and Chen, X. and Chow, E.Y.S. and Corpe, L.D. and Crozatier, C.G. and D'Eramo, L. and Dahbi, S. and Dannheim, D. and Daubard, G. and Davydov, Y. and Debevc, J. and Degerli, Y. and Delagnes, E. and Deliot, F. and Dhellot, M. and Dinaucourt, P. and Di Gregorio, G. and Dos Santos De Assis, P.J. and Duan, C. and Duarte, O. and Dulucq, F. and Ehrecke, J. and El Ghazali, Y. and El Moussaouy, A. and Falou, A. and Fan, L. and Fan, Y. and Fan, Z. and Farman, K. and Fassi, F. and Feng, Y. and Ferreira, M. and Filthaut, F. and Fischer, F. and Fusté, P. and Fu, J. and García Rodriquez, J. and Gaspar De Andrade, G. and Gautam, V. and Ge, Z. and Gonçalo, R. and Gouighri, M. and Grinstein, S. and Gritsay, K. and Guilloux, F. and Guindon, S. and Haddad, A. and Hammoud, S.E.D. and Han, L. and Henriques Correia, A.M. and Hidaoui, M. and Hiti, B. and Hofner, J. and Hou, S. and Hsu, P.J. and Huang, X. and Huang, Y. and Hu, K. and Insa, C. and Jeglot, J. and Jia, X. and Kramberger, G. and Kuriyama, M. and Ky, B.Y. and Lacour, D. and Lafarge, A. and Lakssir, B. and Lantheaume, A. and Laporte, D. and de La Taille, C. and Leite, M.A.L. and Leopold, A. and Li, H. and Li, L. and Li, M. and Li, S. and Li, S. and Li, Y. and Li, Z. and Liang, S. and Liang, Z. and Liu, B. and Liu, K. and Liu, K. and Liu, Y.L. and Liu, Y.W. and Lucio Alves, F.L. and Lu, M. and Lu, Y.J. and Lyu, F. and Macina, D. and Madar, R. and Makovec, N. and Malyukov, S. and Mandić, I. and Manoussos, T. and Manzoni, S. and Martin-Chassard, G. and Martins, F. and Masetti, L. and Mazini, R. and Mazzeo, E. and Ma, K. and Ma, X. and Menegasso, R. and Meyer, J-P. and Miao, Y. and Migayron, A. and Mihovilovic, M. and Milovanovic, M. and Missio, M. and Moskalenko, V. and Mouadili, N. and Moussa, A. and Nikolic-Audit, I. and Ohm, C.C. and Okawa, H. and Okkerman, S. and Ouchrif, M. and Pénélaud, C. and Parreira, A. and Pascual Dias, B. and de Paula, R.E. and Pinol Bel, J. and Puhl, P.-O. and Puigdengoles Olive, C. and Puklavec, M. and Qin, J. and Qi, M. and Ren, H. and Riani, H. and Ridouani, S. and Rogozin, V. and Royer, L. and Rudnyckyj, F. and Saad, E.F. and Saito, G.T. and Salem, A. and Santos, H. and Scarfi, S. and Schwemling, Ph. and Seguin-Moreau, N. and Serin, L. and Serrano Fernandez, R.P. and Shaikovskii, A. and Sha, Q. and Shan, L. and Shen, R. and Shi, X. and Skomina, P. and Smitmanns, H. and Snoek, H.L. and Soulier, A.P. and Stein, A. and Stenzel, H. and Strandberg, J. and Sun, W. and Sun, X. and Sun, Y. and Tan, Y. and Tariq, K. and Tayalati, Y. and Terzo, S. and Torrento Coello, A. and Trincaz-Duvoid, S. and Vande Voorde, U.M. and Velkovska, I. and Vieira, R.P. and Vieira Lopes, L.A. and Visibile, A. and Wang, A. and Wang, C. and Wang, S.M. and Wang, T. and Wang, T. and Wang, W. and Wang, Y. and Wang, Y. and Wan, J. and Weitzel, Q. and Wu, J. and Wu, M. and Wu, W. and Wu, Y. and Xia, L. and Xu, D. and Xu, H. and Xu, L. and Yan, Z. and Yang, H. and Yang, H. and Yang, X. and Yang, X. and Ye, J. and Youbi, I. and Yuan, J. and Zahir, I. and Zeng, H. and Zhang, D. and Zhang, J. and Zhang, L. and Zhang, Z. and Zhao, M. and Zhao, Z. and Zheng, X. and Zhou, Z. and Zhu, Y. and Zhuang, X.},
title = {Beam-test evaluation of pre-production Low Gain Avalanche Detectors for the ATLAS High Granularity Timing Detector},
journal = {Journal of Instrumentation}
}

@article{Fusté_2026,
doi = {10.1088/1748-0221/21/07/C07015},
url = {https://doi.org/10.1088/1748-0221/21/07/C07015},
year = {2026},
month = {jul},
publisher = {IOP Publishing},
volume = {21},
number = {07},
pages = {C07015},
author = {Fusté, P. and on behalf of the ATLAS HGTD collaboration},
title = {Characterization of ALTIROC-A modules for the ATLAS High-Granularity Timing Detector},
journal = {Journal of Instrumentation}
}


\end{document}